\documentclass[11pt,letterpaper]{article}
\usepackage[margin=1.02in,top=.91in,bottom=.95in]{geometry}
\usepackage{amsmath,amssymb,booktabs,graphicx,xcolor,microtype}
\usepackage{caption}
\usepackage{hyperref}
\definecolor{ink}{HTML}{163953}
\definecolor{blue}{HTML}{175C89}
\hypersetup{colorlinks=true,urlcolor=blue,citecolor=blue,linkcolor=blue,pdfauthor={Victor Zhang},pdftitle={Charge response and the choice of learning variables in half-filled Hubbard chains}}
\newcommand{\R}{\mathbb{R}}
\newcommand{\one}{\mathbf{1}}
\newcommand{\calV}{\mathcal V}
\newcommand{\calD}{\mathcal D}
\newcommand{\tr}{\operatorname{tr}}
\newcommand{\avg}[1]{\langle #1\rangle}
\newcommand{\norm}[1]{\lVert #1\rVert}
\newcommand{\arx}[1]{\href{https://arxiv.org/abs/#1}{arXiv:#1}}
\newcommand{\fig}[2]{\begin{center}\includegraphics[width=.99\linewidth]{#1.pdf}\captionof{figure}{#2}\end{center}}
\newcommand{\subhead}[1]{\par\medskip\noindent\textbf{#1.}\enspace}
\begin{document}
\begin{center}
{\color{ink}\LARGE\bfseries Charge response and the choice of learning\\[4pt] variables in half-filled Hubbard chains\par}
\vspace{9pt}
{\large Victor Zhang}\\[3pt]
{\small\href{mailto:zxjzxj9@gmail.com}{\texttt{zxjzxj9@gmail.com}}}
\end{center}
\begin{abstract}
Should one fit the density functional directly or learn the ground energy as a concave function of the external potential and then take its conjugate?
We compare both routes on 115,328 exact-diagonalization examples from open Hubbard chains of six to ten sites. With scalar standardization, a concave potential network gives smaller mean ground-energy errors than a signed density network in all 27 parameter cells at 32 training potentials and in seven cells at 512. A strong-coupling expansion identifies a spin-weighted path Laplacian that determines the leading charge response. Using its square root and inverse square root to transform the conjugate variables changes the ranking at strong coupling. For ten sites, $U/t=12$ and a disorder half-width of $2t$, this transformation reduces the error of a convex density network from $43.0$ to $27.5$ in units of $10^{-6}t$ at 1,024 samples. On independent data the reduction persists under a doubled iteration cap, from $18.2$ to $13.2$ in the same units. Under this cap the original gap between the two signed models shrinks to $0.3$. The full local susceptibility also predicts the energy gained by optimizing the learned dual much more accurately than a scalar approximation. These results distinguish the benefits of concavity in optimization from those of choosing a representation for regression.
\end{abstract}
\section{Which quantity should be learned?}
For a given potential, a differentiable energy model supplies both the ground energy and the site occupations in one evaluation. Its conjugate gives a density functional after an optimization. Direct regression on densities exchanges these computational roles. Both approaches can use the same ground-state calculation, but a small error in a scalar value need not imply an accurate optimizing density or potential.

The variational structure follows from convex duality \cite{lieb}. Potential-functional approximations \cite{cangi}, learning in random fields \cite{ryczko}, and variational energy models \cite{das} motivate the potential route. Direct functional learning on Hubbard chains has been studied by Nelson et al.\ \cite{nelson} and Salmon et al.\ \cite{salmon}. Related work addresses convex neural approximation of regularized functionals \cite{laestadius} and the sensitivity of maps from density to observables \cite{arnstein}. On graphs, uniqueness requires care \cite{penz}.

We compare both directions on identical finite-system examples, isolate the effect of the sign constraint, and use the exact charge response to test a local prediction for the error introduced by optimization. An exploratory comparison motivated a focused replication at ten sites. We then added a symmetric control for convexity and a change of coordinates derived from a spin chain. The aim is to identify which conclusions survive these controls.

Two distinctions organize the analysis. A bounded conjugate is stable in the uniform norm, while the potential at which it is attained can be sensitive to directional errors in the learned density. Separately, a fixed iteration cap measures practical learning performance and can obscure a difference in optimization speed. We address the first issue using response matrices from the many-body Hamiltonian and the second by repeating the focused comparison at a larger budget.
\clearpage
\section{The two variational problems}
We take an even open chain with $N_\uparrow=N_\downarrow=L/2$, hopping $t>0$, and
\begin{equation}
 H(v)=-t\sum_{i=1}^{L-1}\sum_\sigma(c^\dagger_{i\sigma}c_{i+1,\sigma}+\mathrm{h.c.})
 +U\sum_i\hat n_{i\uparrow}\hat n_{i\downarrow}+\sum_i v_i\hat n_i .
\end{equation}
Set $P=I-\one\one^\top/L$, $\calV=P\R^L$, $d=L-1$, and $x=n-\one$. We work on $\calV$ so $v^\top n=v^\top x$. All inverses and eigenvalue statements below refer to this subspace. The ensemble domain is $\calD=\{x\in\calV:\norm{x}_\infty\le1\}$. Indeed, $n/2$ belongs to the convex hull of fixed-size binary occupation vectors for each spin. Products of mixtures realize their sum.
Writing $F(x)$ for the constrained-search functional at $\one+x$, we have
\begin{equation}
 E(v)=\min_{x\in\calD}\{F(x)+v^\top x\},\qquad
 F(x)=\sup_{v\in\calV}\{E(v)-v^\top x\}.
 \label{dual}
\end{equation}
The finite-dimensional ensemble search defines a closed convex function by compactness and mixing. Equation~\eqref{dual} follows by minimizing over states and biconjugating. At a ground-state pair $x=\nabla E(v)$ and $\nabla F(x)=-v$. Particle-hole transformation at half filling makes both functions even in these coordinates. Chain reversal is also a symmetry.

\subhead{Strict response on this chain}
Order the orbitals by spin and then by site. The hopping matrix is nonpositive off the diagonal, and nearest-neighbor moves connect all configurations in the sector. Perron--Frobenius positivity gives a simple ground state $\psi$ with full support. For $a\in\calV$, put $A=\sum_i a_i\hat n_i$ and $b=(A-\avg{A})\psi$. Second-order perturbation theory gives
\begin{equation}
 a^\top S(v)a=2\avg{b,(H-E)_{\psi^\perp}^{-1}b},\qquad
 S(v)=-\nabla^2 E(v).
 \label{spectral}
\end{equation}
A zero right-hand side forces $A$ to be constant on every configuration. Keeping one spin fixed and exchanging any occupied site with an empty one in the other spin forces all $a_i$ to agree. Thus $S$ is positive definite on $\calV$. The inverse function theorem gives $\nabla^2 F(x)=S(v)^{-1}$ locally. This proof uses the open chain and the fixed spin sector.

\subhead{What the numerical conjugate recovers}
Our potential domain is $K_W=\{v\in\calV:\max v_i-\min v_i\le 2W\}$, the projection of a cube. Every test density has a generating potential in this domain. Hence restricting the exact supremum to $K_W$ preserves its value there. For these densities,
\begin{equation}
 |\widehat F_{K_W}(x)-F(x)|\le \sup_{u\in K_W}|\widehat E(u)-E(u)|.
\end{equation}
This bound follows by comparing the objectives pointwise. The right side is a uniform error, which a test MAE cannot certify. A restricted conjugate is convex even for a nonconcave input. Concavity of $\widehat E$ makes its evaluation a convex optimization problem. Neither statement guarantees physically admissible gradients or accurate inversion.
\clearpage
\section{A spin-chain metric for charge response}
Let $(Dv)_i=v_{i+1}-v_i$ and $P_i^s=1/4-\mathbf S_i\cdot\mathbf S_{i+1}$ be the nearest-neighbor singlet projector. At half filling and fixed $L$, one hop out of the singly occupied manifold costs $U\pm(Dv)_i$. The two virtual processes lower the bond singlet energy and leave the triplet unchanged. The second-order effective operator is \cite{yu}
\begin{equation}
 H^{(2)}=-2t^2\sum_i\left[\frac{1}{U+(Dv)_i}+
 \frac{1}{U-(Dv)_i}\right]P_i^s .
\end{equation}
Take $p_i=\avg{P_i^s}$ in the ground state of $-\sum_j P_j^s$ in the zero-magnetization sector. Since the first derivatives of the couplings vanish at zero field, differentiating the lowest eigenvalue twice requires only these expectations. We obtain
\begin{equation}
 S(0)=\frac{t^2}{U^3}K+O_L(t^4/U^5),\qquad
 K=8D^\top\operatorname{diag}(p_i)D .
 \label{spin}
\end{equation}
For the remainder, scale the Hamiltonian by $U$ and use variables $t/U$ and $v/U$. Near zero the singly occupied cluster is separated from charge excitations. Its analytic effective matrix is even in hopping by sublattice sign reversal, which acts as a scalar on that cluster. After extracting the quadratic order, the lowest spin eigenvalue is simple at fixed $L$. The next energy term is therefore of order $t^4/U^3$ with a smooth coefficient in $v/U$. Two field derivatives give the stated order. There is no uniform claim for growing $L$ or near charge resonances.

A staggered spin rotation makes the spin ground-state amplitudes strictly positive by the same connectivity argument. Each transformed bond projector has positive diagonal weight on antiparallel configurations and nonnegative off-diagonal entries. Thus $p_i>0$ and $K$ is positive on $\calV$. In particular $\norm{S(0)^{-1}}_2$ grows as $U^3/t^2$ at fixed $L$, whereas $\kappa_2(S(0))$ tends to $\kappa_2(K)$.

\fig{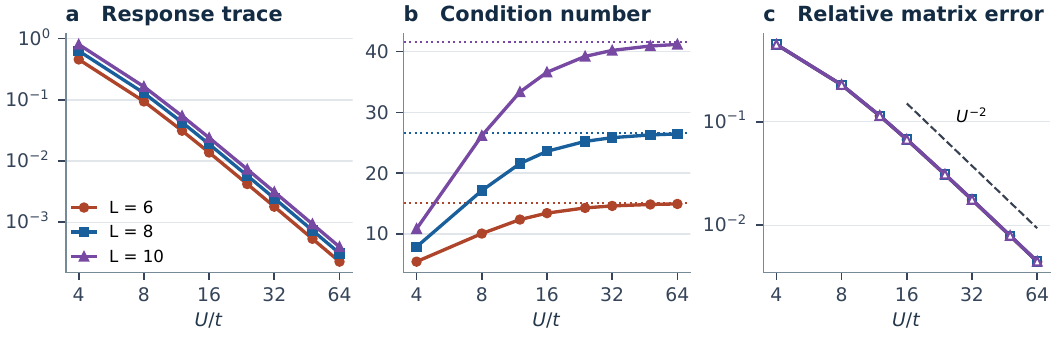}{Zero-field response in hopping units. Dotted lines show $\kappa_2(K)$, equal to 15.03, 26.66 and 41.51 for increasing $L$. Panel c shows $\norm{U^3 S(0)/t^2-K}_{\rm F}/\norm{K}_{\rm F}$. The three curves nearly coincide.}

For $U/t=24,32,48,64$, slopes from log--log fits to the trace are between $-2.979$ and $-2.977$. The relative matrix error has slopes near $-1.975$. From $U/t=16$ to 64 at $L=10$, the smallest eigenvalue falls by a factor of 66.5 while the condition number rises from 36.6 to 41.2.
\clearpage
\section{Experimental design}
We use $t=1$ from here on. For each $(L,U,W)\in\{6,8,10\}\times\{4,8,12\}\times\{1,2,3\}$, draw independent site values uniformly on $[-W,W]$ and subtract their mean. We reuse the underlying unit draws across $U,W$ at each length. Each model is fitted separately in each cell. The six training streams have nested prefixes $m=32,128,512$. Each cell has a shared test set of 384 potentials. The \emph{anchor} $(10,12,2)$ has twelve streams and also $m=1024$. Grid summaries always use the first six streams. This design gives 102,528 examples. A separate follow-up at the anchor has twelve fresh 1,024-example streams and 512 new test points, adding 12,800 examples. We do not count symmetry copies as data.

\subhead{Matched networks}
The density model fits $F(x)$ with gradient label $-v$. Potential models fit $-E(v)$ with gradient label $-x$. Both labels are available from the same eigenpair. We fit a scalar function to an input $z$, averaging the following expression over both signs of $z$ and both chain orientations,
\begin{equation}
 f(z)=c+\frac{1}{\sqrt{48}}\sum_{j=1}^{48} a_j
 \sqrt{1+(w_j^\top z+b_j)^2},\qquad w_j\in\calV .
\end{equation}
With $a_j\ge0$ the function is convex by construction \cite{amos}. Signed weights allow either curvature. We standardize the input by its pooled training standard deviation and center and scale the value. By the chain rule the standardized derivative target is multiplied by the input scale and divided by the output scale. We minimize
\begin{equation}
 m^{-1}\sum_{r=1}^m\left[(f_r-y_r)^2+\tfrac12\norm{\nabla f_r-g_r}_2^2\right]
 +10^{-7}\norm{\theta_{\setminus c}}_2^2 .
\end{equation}
The primary fits use L-BFGS-B for up to 800 iterations. Seeds pair the training draw and initialization across methods. Doubling the iteration cap and dropping derivative supervision on the potential side are separate tests.

\subhead{Balanced coordinates}
The quadratic energy near zero has metric proportional to $K$. Its conjugate has metric proportional to $K^{-1}$. We therefore also train in $z_E=K^{1/2}v$ and $z_F=K^{-1/2}x$. Their pairing is $v^\top x$, and both leading Hessians become isotropic up to scale. The derivative targets become $-z_F$ and $-z_E$, respectively. No test response enters training. The transformation changes the derivative loss metric, effective regularization and initialization together. The representable network class is unchanged.

\subhead{Outputs}
Density fits supply $F$ and $v$ at exact test densities by evaluation and differentiation. Minimization over $\calD$ supplies $E$ and $n$. Potential fits supply $E$ and $n$ directly, and $F$ and $v$ by maximization over $K_W$. We score whole-chain energy MAEs, site-averaged density MAEs and site-averaged potential MAEs in the zero-mean gauge. All four are distinct tasks.

\begin{center}\small
\begin{tabular}{lcccc}
\toprule
 & Signed $F$ & Convex $F$ & Signed $-E$ & Convex $-E$\\
\midrule
Scalar standardization & F & G & E & C\\
Balanced, then standardized & D & H & T & J\\
\bottomrule
\end{tabular}
\end{center}
\noindent The letters identify fitted models throughout. The initial three-way comparison uses F, E and C. G and the balanced networks are follow-up controls. B denotes a convex polynomial potential model introduced in Section~\ref{bond}.
\clearpage
\section{When does the apparent ranking change?}
\subhead{A replication at strong coupling}
At the anchor with $m=1024$, fitting the potential directly reduces ground-energy error relative to minimizing the signed density network by 19.6\% for E and 14.9\% for C. For E minus F the paired mean difference in units of $10^{-6}t$ is $-7.84$ with a 95\% interval $[-12.78,-3.43]$. For C minus F it is $-5.95$ $[-11.60,-1.03]$. The C minus E difference is $+1.88$ $[-0.78,4.63]$. The data thus resolve a difference between the original representations more clearly than between the two potential networks.

\fig{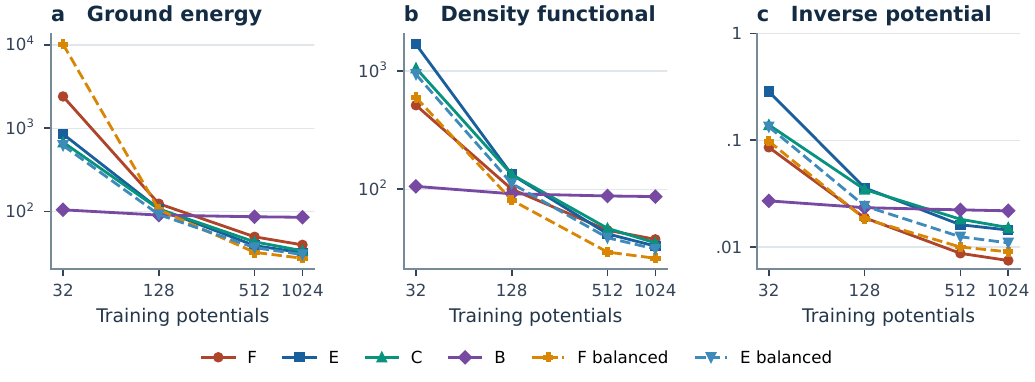}{Learning curves at $(L,U,W)=(10,12,2)$ averaged over twelve streams. Left and middle axes are whole-chain MAEs in $10^{-6}t$. The right axis gives the site-averaged potential MAE in $t$. Dashed curves use balanced coordinates with signed weights.}

\begin{center}
\captionof{table}{Anchor errors across tasks. Columns for $E$ and $F$ use $10^{-6}t$, $n$ uses $10^{-6}$ and $v$ uses $10^{-3}t$. The first column of errors uses 32 samples. Other errors use 1,024.}
\smallskip
\begin{tabular}{lrrrrr}
\toprule
Model & $E_{32}$ & $E_{1024}$ & $F_{1024}$ & $n_{1024}$ & $v_{1024}$\\
\midrule
F \quad density &2413.6&39.91&37.65&47.46&7.47\\
G \quad convex density &1364.3&42.96&39.37&52.18&7.69\\
E \quad potential &853.3&32.07&33.02&36.18&14.42\\
C \quad concave potential &681.3&33.95&35.15&40.26&15.22\\
\midrule
D \quad balanced F &10209.3&27.55&26.03&35.03&9.02\\
H \quad balanced G &2231.0&27.54&25.79&36.37&8.70\\
T \quad balanced E &623.0&30.53&31.16&35.34&10.94\\
J \quad balanced C &623.0&32.44&33.43&38.51&11.56\\
B \quad bond polynomial &105.2&85.55&86.73&56.64&21.83\\
\bottomrule
\end{tabular}
\end{center}

At 32 examples C improves over E in all twelve streams, with a difference of $-172$ $[-238,-111]$. At 1,024, F still gives a smaller inverse-potential error than either E or C. Comparing reconstructed functional values, the C minus F difference is $-2.50$ $[-7.46,2.16]$. Good forward energies do not settle the inverse task.
\clearpage
\subsection{Disorder amplitude and chain length}
At $m=32$ the concave potential model C beats the signed density model F in mean ground-energy error in 27 of 27 cells. E beats F in 26. At $m=128$ these counts fall to 6 and 8, and at $m=512$ they are 7 and 10. C improves over E in 21, 4 and 4 cells, respectively. These are paired descriptive counts. Shared draws preclude treating cells as independent trials.

\fig{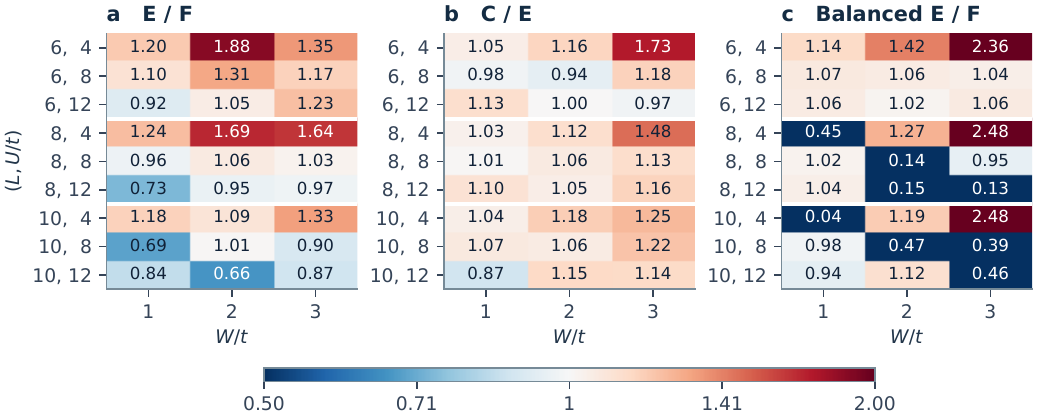}{Ground-energy MAE ratios at $m=512$, six streams per cell. Blue favors the numerator. Panel c compares T to D. Color saturates outside $[0.5,2]$, and numbers show the actual ratios. A displayed 1.00 can hide a small difference.}

With $L=10$ and fixed $W/U=1/4$, the E/F ratio goes from 1.18 to 1.01 to 0.87 as $U$ rises from 4 to 8 to 12. At fixed $W=2$ the ratios are 1.09, 1.01 and 0.66. At $L=6$, $U=12$ and $W=2$ the ratio remains 1.05. Thus the advantage in this grid depends on both length and field range. Holding the relative field fixed weakens the effect at the longest length. Three lengths do not identify a scaling threshold.

\subhead{Changing coordinates on both sides}
At the anchor with 1,024 samples, transforming G to H reduces its energy MAE by $15.42$ $[10.68,20.70]$. The signed analogue F to D gains $12.36$ $[8.47,16.88]$. H beats J by $4.90$ $[0.87,8.57]$, whereas the difference between D and T is less resolved. With $m=512$, H beats J in 23 cells compared with 16 for G over C. At $m=32$, H beats J in only seven cells.

\subhead{A failure of the signed density model}
At $(10,4,1)$ and $m=512$, D gives an energy MAE of $4495$ compared with $189$ for H in $10^{-6}t$. Its density search reaches the box boundary in 1.87\% of tests. The average over runs of the 95th percentile error is $21516$. Starting only at uniform density reduces the MAE to $3907$, still far above H. A small rate of negative curvature at exact densities (0.043\%) does not exclude low spurious minima elsewhere.
\clearpage
\subsection{An independent test of the training budget}
The balanced-coordinate comparison was added after examining the initial results. We therefore repeat it with new training data, test potentials and initialization seeds at the anchor. Fits with iteration caps 800 and 1,600 start from the same parameters. The test set is used only for scoring.

\begin{center}
\captionof{table}{Independent follow-up at 1,024 training potentials. Each entry averages twelve streams on 512 shared tests. Both energy columns and functional errors are in $10^{-6}t$. Density errors are in $10^{-6}$.}
\smallskip
\begin{tabular}{lrrrrrr}
\toprule
&\multicolumn{3}{c}{800 iterations}&\multicolumn{3}{c}{1,600 iterations}\\
\cmidrule(lr){2-4}\cmidrule(lr){5-7}
Model & $E$ & $F$ & $n$ & $E$ & $F$ & $n$\\
\midrule
F &38.99&36.87&46.40&17.71&17.17&21.87\\
G &40.40&37.83&49.66&18.18&17.30&23.29\\
E &33.99&35.19&38.17&17.42&17.85&19.57\\
C &36.15&37.90&41.26&17.84&18.25&20.73\\
\midrule
D &24.35&23.18&31.18&16.37&12.77&38.98\\
H &26.34&24.64&34.67&13.21&12.52&17.87\\
T &32.10&33.20&37.71&16.05&16.36&19.56\\
J &32.16&33.33&38.51&15.21&15.52&19.08\\
\bottomrule
\end{tabular}
\end{center}

At 800 iterations the E minus F energy difference is $-5.00$ $[-9.76,-1.09]$. At 1,600 it is $-0.29$ $[-1.84,1.18]$. C minus F is $-2.84$ $[-8.49,2.10]$ and $+0.13$ $[-2.42,2.54]$, respectively. Doubling the budget approximately halves several errors. This comparison cannot establish a difference in asymptotic approximation rates.

H improves over G under both caps. The energy differences are $-14.06$ $[-17.85,-10.58]$ and $-4.97$ $[-6.92,-3.11]$. For H versus J we obtain $-5.82$ $[-8.88,-2.56]$ and $-2.00$ $[-3.83,0.11]$. The most reproducible improvement at this anchor is the coordinate change within convex density regression. The evidence for a preference between the two balanced constrained models weakens at the larger budget.

The high density error of D at 1,600 iterations coincides with a large energy outlier in a single run. Its seed 8 energy MAE is about $48$ with three starts and $12$ with only the uniform start. We retain all runs. A lower optimized objective can harm prediction when the learned surface has unphysical minima.

\subhead{Training on scalar energies alone}
Replacing the value-and-gradient loss by the value term and the same weight penalty gives energy errors of 189.86 and 186.52 for E and C at 800 iterations. The corresponding conjugate errors are 247.35 and 239.30. At 32 examples the energy errors reach 5869 and 5766. Energy-only training is feasible but much less data-efficient here. These fits use the same optimizer and penalty, with no retuning for the altered loss.

The effect also appears in the inverse problem. For the concave model at 1,024 examples, omitting derivative labels increases the site potential MAE from 0.0156 to 0.0617 and the fraction of maximizers on the field boundary from 2.20\% to 14.60\%. With exact diagonalization, the density can be evaluated from the eigenvector already used for the energy. This comparison does not price the cost of derivative labels from other electronic-structure solvers.
\clearpage
\section{How much does the optimizer change the energy?}
Let $\widehat E=E+\epsilon h$ for a fixed smooth $h$ and a ground pair $(v,x)$ in the interior. Write $r=\nabla\widehat E(v)-x$. The gain relative to using the true potential in the learned objective is
\begin{align}
 G_E &= \widehat F_{K_W}(x)-[\widehat E(v)-v^\top x], \nonumber\\
 \widehat F_{K_W}(x)-F(x)&=\epsilon h(v)+G_E .\label{decomp}
\end{align}
With exact maximization $G_E\ge0$. At $\epsilon=0$ strict concavity gives the unique maximizer. Compactness keeps maximizers near it for small perturbations. Expanding stationarity and the objective there gives
\begin{equation}
 \widehat v-v=S^{-1}r+O(\epsilon^2),\qquad
 G_E=\tfrac12 r^\top S^{-1}r+O(\epsilon^3).
\end{equation}
Indeed, stationarity reads $0=r-S\delta v+O(\norm{\delta v}^2+|\epsilon|\norm{\delta v})$. The implicit function theorem gives $\delta v=O(\epsilon)$. Substitution into $r^\top\delta v-\tfrac12\delta v^\top S\delta v$ gives the quadratic term. For $\widehat F=F+\epsilon f$ and $s=-\nabla\widehat F(x)-v$, the corresponding formulas are
\begin{equation}
 \widehat x-x=Ss+O(\epsilon^2),\qquad
 G_F=\widehat F(x)+v^\top x-\widehat E(v)=\tfrac12 s^\top Ss+O(\epsilon^3).
\end{equation}
These are local expansions for fixed $L,U,v$ and smooth perturbations. For a residual aligned with the softest mode, the potential displacement per unit residual is $1/\lambda_{\min}(S)$. A large displacement can coexist with a small value error. Equation~\eqref{decomp} also shows that the gain can partly cancel the signed error of the original fit.

\fig{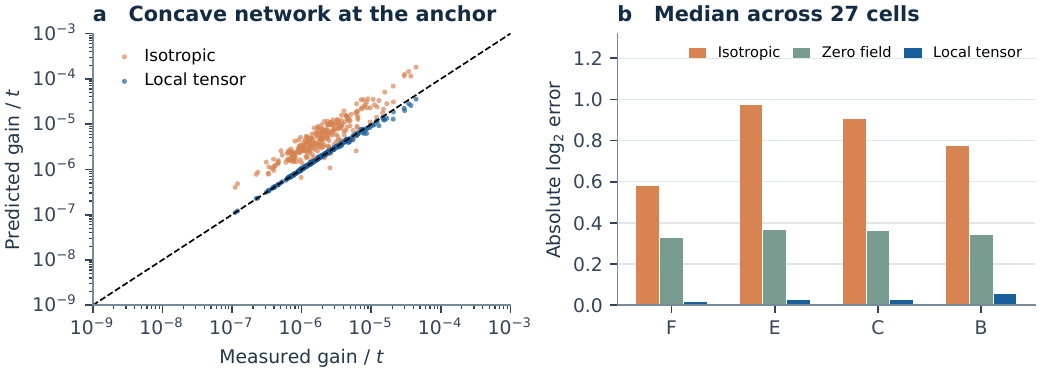}{Left, predicted and measured gains for C on 283 retained cases out of 288 at $m=512$. Right, the median of cell medians of $|\log_2(q/G)|$ for the predicted quadratic form $q$. The scalar comparison replaces $M=S^{-1}$ or $S$ by $I\tr(M)/d$. The zero-field comparison uses the corresponding matrix at $v=0$.}

At $m=512$ we use the first 48 test potentials and six streams per cell. For F, E, C and B we retain 100, 98.8, 98.4 and 95.6\% of cases after the interior, stationarity and positive-gain checks in Appendix~\ref{checks}. For C, median log errors are 0.026, 0.359 and 0.906 for local, zero-field and scalar estimates. The median within-cell Spearman correlation for the local estimate is 0.999. This diagnostic uses exact test responses. The original value error in Eq.~\eqref{decomp} remains unknown at inference.
\clearpage
\section{A compact baseline and a wider field range}\label{bond}
The virtual-hop denominators underlying Eq.~\eqref{spin} suggest even powers of bond differences. We allow the quadratic to be nonlocal, since the spin expression is asymptotic. Model B fits
\begin{equation}
 -\widehat E(v)=a+\tfrac12 v^\top Qv+
 \sum_{i=1}^{L-1}\sum_{p\in\{4,6,8\}} c_{ip}(Dv)_i^p,\qquad
 Q\succeq0,\quad c_{ip}\ge0 .
\end{equation}
Reflection ties the coefficients. This gives 19, 29 and 41 scalar parameters at the three lengths. The ten-site neural models store 577 parameters before removing gauge redundancy. We compare B to a signed version A, a quadratic-only fit Q and an energy-only fit V. The ansatz encodes a local nonlinear correction to a global quadratic. It omits mixed higher powers on different bonds.

\begin{center}
\captionof{table}{Ground-energy MAE in $10^{-6}t$ at the anchor (twelve streams). The last column uses the first six streams at $m=512$ and only the 344 of 384 wider-field tests outside the training support.}
\smallskip
\begin{tabular}{lrrrrr}
\toprule
Model & 32 & 128 & 512 & 1,024 & Outside $K_2$\\
\midrule
Q, quadratic &425.3&366.1&348.4&348.3&4057.9\\
A, signed &110.8&91.0&86.9&85.6&840.5\\
B, constrained &105.2&90.9&86.8&85.5&697.7\\
V, scalar only &534.5&103.9&88.2&85.6&851.3\\
\midrule
F &2413.6&124.6&49.9&39.9&46301.2\\
E &853.3&107.8&39.1&32.1&2728.5\\
C &681.3&107.4&43.4&34.0&3013.1\\
H &2231.0&122.0&38.6&27.5&43501.9\\
\bottomrule
\end{tabular}
\end{center}

With 32 potentials, B gives an energy MAE about one sixth that of C at the anchor. B beats C in 18 of 27 cells at that budget, but only two at 512. By 1,024 examples the difference between A and B is negligible. The plateau is consistent with missing nonlinear features. At the anchor, B with 32 examples roughly matches C with 128. The comparison concerns these two measured budgets only.

\subhead{Extrapolation}
We train at $W=2$ and test at $W=3$. Because the supports overlap, we isolate cases with $\max v_i-\min v_i>4$. The counts are 247, 299 and 344 for increasing $L$. For $U=8,12$ B beats E and C on this subset at all lengths. For $U=4$ it loses to both at all lengths. At $(10,4)$, B and E give MAEs of 0.1875 and 0.0879. The expansion motivating the polynomial need not be accurate when potential drops compete with $U$. The density models exhibit especially large errors under the wider fields at $U=12$. The potential models evaluate energies directly even when the test density would be difficult to locate variationally. For conjugate evaluations on the wider set we enlarge the domain to $K_3$.
\clearpage
\section{Implications and scope}
Learning the concave energy and taking a restricted conjugate works accurately on representable test densities in these finite chains. The constraint gives a tractable inverse problem and often helps with few examples. A signed network trained on the same information frequently attains similar or smaller errors once more data are available. The initial preference for the potential route at strong coupling depends on how coordinates and training effort are matched. Introducing the spin-chain metric consistently improves the convex density model at the ten-site anchor in both data batches.

There are practical reasons to keep both routes. If only forward energies and densities are required, the potential model avoids a variational solve. When the target is the inverse potential at a supplied density, differentiating a density model avoids that solve instead. In a weak charge-response mode the sensitivity of the latter target to density error increases rapidly with interaction strength. Uniformly distributing fields therefore does not uniformly cover densities.

This benchmark holds the filling, spin sector and open boundaries fixed. It tests neither size transfer nor densities outside the image of the sampled fields. The chain geometry makes the positivity argument unusually simple. We have not separated the effects of the transformed loss from those of optimization, or compared architectures at matched wall time. In particular, data efficiency here counts distinct Hamiltonians. A claim about molecular chemical accuracy, continuum orbital-free functionals or a thermodynamic phase boundary would require different evidence.

\appendix
\section{Numerical checks and reproducibility}\label{checks}
\subhead{Reference states}
The sector dimension is $M^2$ for $M=\binom{L}{L/2}$. Exchange of the two occupation strings commutes with the real matrix, so its unique positive ground vector is symmetric. We use orthonormal symmetric pairs, reducing the dimension at ten sites from 63,504 to 31,878. Starting from the zero-field eigenvector, a diagonally preconditioned conjugate-gradient Rayleigh minimization uses exact two-dimensional line searches. Sparse Lanczos is a fallback. We evaluate $F$ as $\avg{H(0)}$ and check $E=F+v^\top n$. All stored ground-state residual norms are below $1.01\times10^{-10}$.

For the first test example in each of the 27 cells we repeat the solve with full-sector sparse Lanczos using the same Hamiltonian construction and a uniform start. The maximum differences in $E$, $F$ and any site density are $1.69\times10^{-14}$, $5.42\times10^{-11}$ and $1.69\times10^{-11}$, respectively. These checks test reduction and eigensolution, sharing the underlying basis construction.

\subhead{Response solves}
Use a Helmert matrix $B_0$ with orthonormal rows spanning $\calV$. The columns of $R$ are the components of $B_0(\hat n-n)\psi$. We solve
\begin{equation}
 (H-E+\psi\psi^\top)X=R,\qquad S_{\calV}=2 R^\top X .
\end{equation}
Diagonal preconditioning gives relative residuals below $2.01\times10^{-10}$ across 1,296 nonuniform cases and 24 zero-field cases. We symmetrize before diagonalization. The maximum relative discrepancy from centered density differences at step $2\times10^{-4}$ in one fixed random unit direction per cell is $2.22\times10^{-7}$.

\subhead{Independent limits}
For four random fields at each $L=2,6,8,10$ with $U=0$ we check energies and densities against double occupation of the lowest $L/2$ single-particle orbitals. For $L=2$, zero field and $U=4,8,12,64$, we check the analytic energy $(U-\sqrt{U^2+16})/2$ and unit occupations. All absolute discrepancies are below $7\times10^{-14}$.
\clearpage
\subsection*{Fitting and optimization diagnostics}
\subhead{Training details}
Each raw hidden weight is drawn from a centered Gaussian with standard deviation 0.48 and projected by $P$ in the forward pass. Biases are uniform on $[0,2.5]$ and initial $a_j=0.14$. We center the initial predictions with $c$. The penalty acts on raw parameters except $c$. The density implementation uses $4x$ before standardization and $-v/4$ as the corresponding derivative. This scalar cancels during standardization. We use an analytic loss gradient with a separate NumPy implementation for comparison. L-BFGS-B uses a history of 25, gradient tolerance $10^{-10}$ and relative function tolerance $10^{-14}$. Early termination can trigger up to 15 restarts within the cap, with history 12 and function tolerance $10^{-15}$.

For B the reflection-tied pair bases $[(v_i-v_j)/(2W)]^2$ span the quadratic part. Higher bond powers use the same normalization. We eliminate the intercept by centering values and solve bounded linear least squares with the gradient squared weighted by half the pooled training variance of $v$ and ridge $10^{-10}$ on nonconstant coefficients in this basis. We clip negative eigenvalues of $Q$ on $\calV$ to zero and recompute the intercept. This two-step projection need not give the joint constrained optimum. A drops both constraints, Q drops higher powers and V drops derivative observations.

\subhead{Variational accuracy}
We use spectral projected gradients with backtracking and a 1,000-step cap. Neural models use zero and two projected uniform starts on $[-3,3]^L$ for $4x$ or $[-W,W]^L$ for potentials. We select the lowest minimization objective across starts. Convex polynomial models use zero alone and A uses three starts. No exact optimizer is supplied. For the gain diagnostic we rerun on the 48-example subset, which changes the random starts. We require a unit-step projected-gradient residual below $10^{-6}$, a distance in the box or range inequality above $10^{-5}$ in solver coordinates and gain above $10^{-12}$. Primary MAEs include all test cases.

For convex minimizations the suboptimality at $z$ is bounded by $g^\top z+\sup_{y\in\Omega}(-g^\top y)$, where $g$ is the objective gradient and $\Omega$ the feasible set. The support term is $W\norm{Pg}_1$ for potentials and $4\norm{g-\operatorname{median}(g)\one}_1$ for the density solver. The latter follows by placing opposite signs on the two halves of the sorted gradient. At the primary anchor with 1,024 samples, the maximum bound over G, H, C and J is below $3.81\times10^{-8}t$. At 32 samples a G case has a loose bound of 0.264. We independently refine all 475 density searches exceeding the residual threshold across the grid, wider tests and follow-up with sequential least squares programming. The 32-sample anchor MAE changes by $+2.77$ for G and $+1.03$ for F in $10^{-6}t$. No primary 1,024-sample case requires refinement. One follow-up D case at 1,600 iterations changes the mean by $+0.0133$ in these units. Local refinement supplies no global guarantee for signed networks.

\subhead{Physical checks}
At $m=32$ on the in-range six-stream grid, the signed potential network violates concavity at 15.1\% of tested inputs, using a $10^{-7}$ eigenvalue threshold. C has no detected violation. Its predicted density leaves $[0,2]$ on at least one site in 0.029\% of cases. A sign constraint on curvature does not impose all slope bounds.
\clearpage
\subsection*{Statistical and reporting details}
\subhead{Uncertainty}
Every quoted interval is a pointwise paired 95\% percentile bootstrap interval on a mean difference. For error differences $d_{ij}$ with stream $i$ and test potential $j$, a replicate is $\sum_{ij}p_i q_j d_{ij}$. We draw independent empirical frequency vectors $p,q$ by resampling each axis with replacement at its original size. We keep both methods paired, using 5,000 replicates. This avoids treating repeated predictions on a shared test potential as independent. The intervals do not account for choosing the anchor from pilot results, multiplicity, algorithm selection or sampling other disorder laws. Twelve training streams limit tail precision.

\subhead{Data and software}
Code and benchmark tables are on GitHub at \href{https://github.com/zxjzxj9/hubbard-response/tree/1d17122ce8c9d46fb225e1bac922bc6fe30045b3}{\texttt{zxjzxj9/hubbard-response}} (commit \texttt{1d17122}). The companion archive contains all sampled fields, densities, both energy labels and eigenvector residuals, the neural parameters, per-example absolute errors, response matrices, scripts and numerical checks. It includes the initial experimental plan and the subsequent design notes. These are exploratory records without public preregistration. The archived calculations use Python 3.12, NumPy, SciPy and C++17 in double precision. Floating-point and line-search differences can affect optimization across machines.

\subhead{Preparation note}
OpenAI Codex assisted with the experimental design, implementation, execution, analysis and writing of this manuscript. The author approved the manuscript.

\end{document}